\documentclass[prd,thinspace,twocolumn,nofootinbib]{revtex4-2}
\usepackage{amsmath}
\usepackage{subfigure}
\usepackage{natbib}

\usepackage{graphicx}
\usepackage[a4paper, total={7in, 10in}]{geometry}
\usepackage{hyperref}
\hypersetup{
    colorlinks=true,
    linkcolor=blue,
    filecolor=magenta,      
    urlcolor=blue,
    pdftitle={Overleaf Example},
    pdfpagemode=FullScreen,
    }

\usepackage{dcolumn}
\usepackage{bm}

\usepackage{orcidlink}

\def\aap{A\&A}
\def\apj{ApJ}
\def\apjs{ApJS}

\def\mnras{MNRAS}

\def\araa{ARA\&A}       % Annual Review of Astron and Astrophys
\def\apss{ApSS}

\renewcommand{\vec}[1]{\bm{#1}}

\begin{document}

%\title{Imprint of Cosmic Web in Optical Depth- An inevitable effect on Cosmic Background of Radiation at different Frequencies}
\title{Induced Cold Anisotropies on CMB Temperature by Cosmic-Web Optical Depth: A New Probe to the Missing Baryon Problem}
\author{{Suvodip Mukherjee}\orcidlink{0000-0002-3373-5236}}
\email{suvodip@tifr.res.in}
\affiliation{Department of Astronomy \& Astrophysics, Tata Institute of Fundamental Research, \\ 1, Homi Bhabha Road, Mumbai- 400005, Maharashtra, India.}
\author{{Harsh Mehta}\orcidlink{0009-0007-4664-4820}}
\email{harsh.mehta@tifr.res.in}
\affiliation{Department of Astronomy \& Astrophysics, Tata Institute of Fundamental Research, \\ 1, Homi Bhabha Road, Mumbai- 400005, Maharashtra, India.}
\begin{abstract}
We propose a new physical phenomenon arising from the Thomson scattering of the cosmic microwave background (CMB) photons with the anisotropic and inhomogeneous distribution of cold electrons in the over dense regions in the cosmic web, which can give rise to an excess anisotropy in the CMB. This effect can lead to a frequency-independent anisotropic decrement in the CMB temperature, which traces the spatial distribution of excess cold electrons in the cosmic web, which is otherwise difficult to detect. We show that the recent claims of the measurement of the excess cold fluctuations in the CMB in galaxy halos and cosmic filaments can be explained by this phenomenon and lead to an inference of the cold electron column density $\mathcal{D}_{\rm cw} \sim 10^{19}$ cm$^{-2}$ from the low-redshift Universe below $z\sim0.02$. This new technique provides an avenue to discover the cold, non-luminous fraction of electrons in the cosmic web and can shed light on the decades-long missing baryon problem. In future, measuring this signal from multi-frequency observations- from radio to far-infrared- and combining it with the galaxy surveys and also fast radio bursts can make a robust discovery of the multi-phase structure of electron density in the cosmic web.  
\end{abstract}
\date{\today}

\maketitle

%\tableofcontents

\section{Introduction}
The large-scale structure of the matter distribution in the Universe forms a cosmic web, which is traced by the gas and stars. The density distribution of the matter is primarily expected to be governed by the distribution of cold dark matter, which works as the architect of structures from large clusters to cosmic filaments. The gas and stars formed in these structures undergo complicated astrophysical processes, which bring additional fluctuations in the density distribution of the baryonic component.

The interaction of this cosmic web with the cosmic microwave background (CMB) is inevitable and leads to several secondary anisotropies in the CMB, ranging from gravitational lensing \cite{1987A&A...184....1B, Seljak:1995ve, Metcalf:1997ih}, which is a purely gravitational interaction, to inverse Compton scattering of CMB by the hot gas \cite{1969Ap&SS...4..301Z}, which is an electromagnetic interaction. These are some of the well-understood effects in cosmology and their detections have been carried out with high precision for decades-long observations from multiple CMB experiments \cite{Planck:2018lbu, ACT:2023dou,SPT:2023jql, 2016A&A...594A..22P,jqn8-19gx,SPTpol:2026xmb} and are a key science case for the upcoming CMB experiments \cite{SimonsObservatory:2018koc, CMB-S4:2022ght,Sehgal:2020yja}. Though most of the secondary effects are well understood, there remain a few unexplained features \cite{Hansen:2023gra,Cruz:2024xbh,Feldman:2025fkg}. 

One of the intriguing findings from recent studies has shown that there is an unexplained deficit of temperature around low-redshift cosmic structures, namely galaxies of nearly all types \cite{Cruz:2024xbh} and cosmic filaments \cite{Feldman:2025fkg}, detected from the 2MASS survey in at least two redshift bins \cite{Huchra:2011ii}. The effect shows up in stacking of the CMB temperature field in those regions as a net deficit of $\approx -20 \mu$K and also in cross-correlation between galaxies and CMB, with both at a decent statistical significance in order to explain it as a regular feature from noise or known contamination. A key aspect of this signal is that it shows a frequency-dependence consistent with CMB anisotropies and does not exhibit any obvious spatial or frequency correlation with galactic foregrounds. 
{Several studies have shown that the reported CMB temperature decrements around nearby galaxies and cosmic filaments could not be explained by known secondary anisotropies \citep{Luparello2023,Hansen:2023gra,GarciaLambas2024,DominguezFeldman2025}.}

In this paper, we show for the first time that this effect can inevitably arise from the Thomson scattering of the inhomogeneous and anisotropic distribution of cold electrons in the cosmic web which are not at the same temperature as the CMB radiation. When the photons are propagating from the background into these cosmic structures such as galaxies and cosmic filaments, there will be an additional scattering of these photons with the electrons in these systems. As these systems are denser (and inhomogeneous) than the intergalactic medium (IGM) and colder than the gas in the galactic center, these elastic scatterings will cause an additional contribution to the optical depth for the CMB photons along the lines of sight which pass through the cosmic web, in contrast to the line of sight passing through the voids. As a result, this effect will produce an anisotropic optical depth and will be strongly spatially correlated with the underlying matter distribution of the Universe. In the remainder of the paper, we will discuss this physical phenomenon, the key features of this effect, and the possibility of distinguishing it from other physical processes. 

\section{Physical Phenomenon}
The photons from the surface of last scattering, after the formation of the first atoms, propagate nearly freely without interaction with free electrons until the onset of reionization, when the light from the first stars starts to ionize the IGM and leads to scattering between photons and free electrons through Thomson scattering \cite{Barkana:2000fd}. The interaction of the CMB photons with the free electrons continues over the remaining age of the Universe and leads to several observable signatures in the CMB temperature and polarization field due to both the homogeneous and patchy distribution of electrons in the IGM. %One of the key signatures, which will be particularly relevant for the remainder of the paper, is the suppression of power in the CMB temperature anisotropies due to a non-zero value of the integrated line-of-sight optical depth arising from Thomson scattering \cite{WMAP:2003elm, 2020A&A...641A...6P}. The non-zero optical depth is likely to exhibit spatial anisotropy due to fluctuations in the electron density in different lines of sight. This has been extensively studied in the past for the epoch of cosmic reionization, leading to the signature of patchy optical depth. 
%\begin{widetext}
\begin{figure}
    \centering
\includegraphics[width=1.\linewidth]{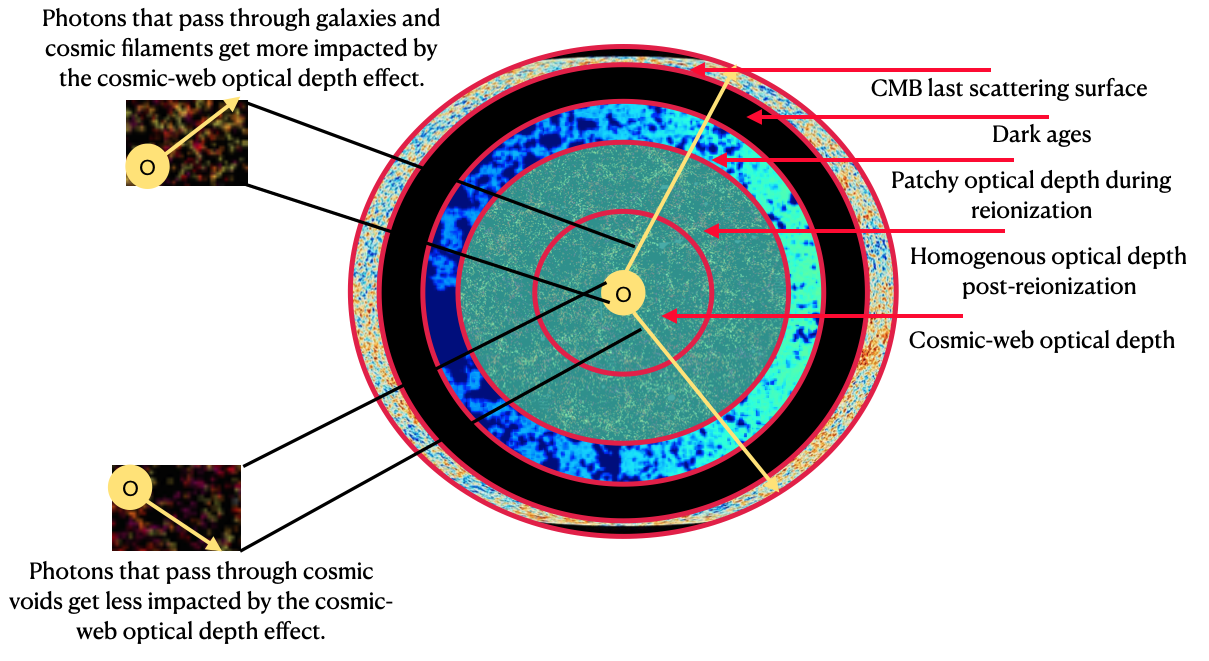}
    \caption{This schematic diagram shows different contributions to the optical depth of CMB photons due to Thomson scattering, and the new cosmic-web optical depth which manifests more pronounced resolvable signatures in the low-redshift Universe due to the cold electrons present in the overdense regions in the cosmic web.}
    \label{fig:sch}
\end{figure}
%\end{widetext}
%As the optical depth is an integrated quantity between the observer and the surface of last scattering, contributions to this quantity arise from all physical systems it has encountered along the line of sight for its entire history of propagation, including both the low-redshift and high-redshift Universe. The key physical aspects which control this signal are the electron density of the system and the physical length of the system. The low-density, large physical-length scales and high-density, small physical-length scales can contribute to this effect substantially. The CMB optical depth, which is usually considered to explain the observed CMB fluctuation, is the former case, arising from the contribution from the former one in the IGM, whereas the second case is usually neglected if the contribution is small. Although this assumption, that the latter case would not be substantial can be usually true, but can have inevitable consequences at low redshift Universe. 

In the very low-redshift Universe,  the cosmic structures are significantly non-linear, and the density of baryons in the cosmic web is high, inhomogeneous, and anisotropic due to several astrophysical processes \cite{Springel:2006vs, Nelson:2018uso, Dave:2019yyq}. As a result, the photons propagating through this cosmic density field will interact with the free cold electrons present over there, and will undergo Thomson scattering. A schematic diagram demonstrating this physical effect is shown in Fig. \ref{fig:sch}. The figure shows that in the cosmic web, around galaxies and cosmic filaments, there will be an excess loss of CMB photons due to Thomson scattering, leading to additional spatial fluctuations in the radiation field. If a line of sight (shown by the yellow arrows) passes through a galactic halo or cosmic filaments, in contrast to passing through a cosmic void, the cosmic-web optical depth will be larger, which can produce fluctuations in CMB intensity. As a result, there will be more positive fluctuations in the cosmic web optical depth in dense regions of the cosmic web and more negative fluctuations in the cosmic web optical depth in cosmic voids. The contribution from this effect will be imprinted on the CMB by two effects: (i) it will produce additional optical depth in the dense regions in the Universe and will follow the spatial distribution of the cosmic web. As a result, the signal from scattering of the CMB photons, emission from local electrons, and velocity flow of the local electrons in the cosmic web will produce additional anisotropies. Henceforth, we will call this effect cosmic-web optical depth $\tau_{\rm cw}$. At large redshifts, over-dense and under-dense regions would not be resolved individually by an instrument beam. Hence the total signal from cosmic-web optical depth would average to zero by cancellation over several over-dense and under-dense regions. But in the nearby Universe at low redshift, where the individual structures in the cosmic web can be well resolved by an instrument beam, it would be possible to identify the fluctuations in over-density and under-density regions separately, without complete cancellation.  The strength of the signal will depend on the anisotropic inhomogeneous distribution of cold electron density present in the cosmic web, which is a complementary thermal Sunyaev-Zeldovich (tSZ) effect which traces the hot electrons in the cosmic web \cite{1969Ap&SS...4..301Z}. 

The strength of this signal on CMB intensity $I_\nu(\hat n)$ for a given line of sight can be written as 
\begin{equation}\label{eq:I}
    I_\nu(\hat n)= I^{\rm B}_\nu(\hat n)\exp(-\bar \tau - \tau_{\rm cw}(\hat n)),
\end{equation}
where $\bar \tau$ is the mean optical depth contribution, and $\tau_{\rm cw}(\hat n)$ is the contribution coming only from the high-density regions in the cosmic web along the line of sight denoted by $\hat n$, which can be written as
\begin{equation}
    \tau_{\rm cw} (\hat n)= \sigma_T\int n^c_e(\hat n) dl, 
\end{equation}
where $n^c_e(\hat n)$ is the density of cold electrons, which are undergoing Thomson scattering of the CMB photons instead of inverse Compton scattering of CMB photons. As a result, this induced cosmic-web optical depth will be independent of CMB photon frequency and will not distort the blackbody distribution of CMB photons. Also, since this is a tiny fluctuation on top of the average optical depth, we can write Eq. \eqref{eq:I} in leading order as
\begin{equation}\label{eq:Ired}
    I_\nu(\hat n)= \bar{I}^{\rm B}_\nu\exp(-\bar \tau - \tau_{\rm cw}(\hat n)) + \delta {I}^{\rm B}_\nu(\hat n)\exp(-\bar \tau),
\end{equation}
where $I^{\rm B}_\nu(\hat n)= \bar {I}^{\rm B}_\nu + \delta {I}^B_\nu(\hat n)$, and we assumed $\delta {I}_\nu(\hat n) \ll \bar {I}^{\rm B}_\nu$. Here the first term is an additional term at the leading order which is coupled with the optical depth originating from cosmic-web optical depth. The second term is the usual CMB spatial anisotropy which couples with the mean optical depth at the leading order. 
The corresponding temperature anisotropy from this new term can be written as
\begin{equation}
    \frac{\Delta T_\nu (\hat n)}{T_{\rm CMB}} = \frac{\Delta I^B_\nu(\hat n)}{\bar I^B_\nu}\mathcal{J}^\nu_{\{I, T_{\rm CMB}\}},
\end{equation}
where $\mathcal{J}^\nu_{\{I, T_{\rm CMB}\}} \equiv (k_BT_{\rm CMB}/h\nu)(1-\exp(-h\nu/k_BT_{\rm CMB}))$ is the Jacobian from intensity to CMB temperature (denoted by T$_{\rm CMB}$), written in terms of the Planck constant and Boltzmann constant. In terms of the cosmic-web optical depth, the temperature gets an additional temperature anisotropy  as
\begin{equation}
    \frac{\Delta T_\nu (\hat n)}{T_{\rm CMB}} = - \tau_{\rm cw}(\hat n) \mathcal{J}^\nu_{\{I, T_{\rm CMB}\}}, 
\end{equation}
which induces cold anisotropies on the CMB (due to the negative sign). Here the negative sign naturally arises from the loss of photons along the line of sight due to scatterings in the overdense regions, and it follows the same frequency dependence as CMB temperature fluctuations, as Thomson scattering is an elastic process and is frequency independent. If the system is at a homogeneous isotropic distribution of the radiation field in equilibrium with CMB temperature, the Thomson scattering from all directions would average to no net effect. However, in the presence of an inhomogeneous anisotropic distribution of electrons in the cosmic web, present at an effective temperature T$_{\rm eff}$ which is not in equilibrium with the CMB radiation, there will be exchanges of energy which can be solved using radiative transfer equation including both the scattering term and the source term. The complete effect of both scattering and emission (source term) along a line of sight on the intensity at frequency $\nu$ can be written as
\begin{align}
    I_\nu(\hat n)= & I^{\rm B}_\nu(\hat n)\exp(-\bar \tau - \tau_{\rm cw}(\hat n)) \\\nonumber & + \int S_\nu(\tau') \exp(-\tau(\hat n)- \tau')d\tau',
\end{align}
where the source term $S_\nu(\tau')$ is the contribution to the emission from the cosmic web with differential optical depth $d\tau'(\hat n)= \sigma_Tn_e(l\hat n)dl$, and would follow a different temperature and spectral dependence than CMB. In the Rayleigh-Jeans (RJ) regime $\nu<< k_BT_{\rm CMB}/h$, for an optically thin system ($\tau_{\rm cw} <<1$), under the assumption of a constant source term at a fixed line of sight with an effective temperature T$_{\rm eff}(\hat n)$, the temperature anisotropy $\Delta T_\nu(\hat n) \sim \tau_{\rm cw}(\hat n)(T_{\rm eff}(\hat n)\mathcal{H}^\nu_{\{I, T_{\rm e}\}}- T_{\rm CMB}\mathcal{J}^\nu_{\{I, T_{\rm CMB}\}})$, where $\mathcal{H}^\nu_{\{I, T_{\rm e}\}}$ is the Jacobian between intensity and temperature for electrons. As a result, the net effect on loss of CMB intensity will not average out in a single line of sight, but will have a contribution from the effective temperature which would follow a different spectral shape for electrons. The signal vanishes if optical depth goes to zero or the effective temperature of electron and CMB monopole are the same. 

 In conjunction with this, the anisotropic matter distribution in the Universe will also induce a velocity field, which will induce an additional local kinematic SZ (kSZ) effect\footnote{We define the sign of KSZ signal such that a source moving away from an observer will produce a decrement in the CMB temperature.} 
\begin{equation}
    \Delta T_\nu (\hat n) \approx -T_{\rm CMB}\tau_{\rm cw}(\hat n)(\vec {v}_{\rm cw}(\hat n).\hat n/c)\mathcal{J}^\nu_{\{I, T_{\rm CMB}\}},
\end{equation}
where ${v}_{\rm cw}(\hat n)$ is the line-of-sight velocity of electrons in the cosmic web. The velocity along different lines of sight will be non-zero, and when averaged over galaxies in the Local Group, a residual contribution remains from the net bulk velocity of the Local Group \cite{Hong:2019new, Whitford:2023oww}. Recent measurements of the local bulk velocity indicate a value of $v_{\rm bulk} \sim 200-400$ km/s that extends out to around 100-200 Mpc/h, in a particular sky direction ($l= 297^\circ$, $b= -7^\circ$) \cite{Watkins:2023rll}. 

To summarise, the combined effect of anisotropy in the matter distribution in the local Universe would lead to both (i) an inhomogeneous and anisotropic electron distribution in the cosmic web with a temperature which is not the same as the CMB temperature and (ii) a non-zero velocity distribution of the electrons in the cosmic web in the local Universe, which would lead to kSZ anisotropies induced by the cosmic web optical depth $\tau_{\rm cw}$. Moreover, as the signature is arising from the cosmic web, it would be tracing the underlying distribution of cold electrons in the outskirts of clusters, galaxies, and cosmic filaments, and would naturally exhibit strong spatial clustering with the matter distribution of the Universe. An important outcome of this effect is that it brings a new probe to the cold baryonic component of the Universe, which is present in a diffuse form in the cosmic web, and is not accounted for when considering the contribution only from luminous baryonic components from hot gas and stars. As a result, measurement of this signature can bring a new way to trace the baryons in the cosmic web and can resolve the decades-long \textbf{Missing Baryon Problem} \cite{2012ApJ...759...23S,2025TMP...223..879P}. 
\section{Estimation of the strength of the signal and its Key Features}

The strength of the signal will depend critically on the spatial distribution of the cold electrons in the cosmic web. In the remainder of the paper, we will only discuss the signal from the dense regions in the cosmic web. One can consider that the spatial distribution of electrons in the cosmic web is composed of hot, warm and cold electrons \cite{2017ARA&A..55..389T}. Though the spatial distribution of the gas in multiphase is not well understood, it is expected and measured that the hot gas with $T>10^8$ K is usually at the center of the cluster and galaxies \cite{2012NJPh...14d5004S}, where the density of electrons is also high, whereas in the outskirts of the galaxies and cosmic filaments, cold electrons with temperature $T<10^6$ K are likely to be present at a lower density \cite{2024A&A...685A...8D}. The hot gas at high density can have substantial efficiency in undergoing inelastic inverse Compton scattering, leading to a distortion in the CMB blackbody by the Sunyaev-Zeldovich (SZ) effect. The gas at the outskirts is not efficient in the inelastic scattering process and will be more pronounced in undergoing elastic scattering such as Thomson scattering. As a result, though the spectral distortion of the CMB photons due to SZ would be negligible for cold electrons, the impact of the additional cosmic-web optical depth will still be present on the CMB. So, we can have two kinds of effects which are induced by the scattering of electrons and photons, which can be written for photons of frequency $\nu$ as 
\begin{widetext}
\begin{align}\label{eq:ta}
    \Delta T^\nu_{\rm SZ}(\hat n)= & \, T_{\rm CMB}\frac{K_B\sigma_T}{mc^2}\int dl T_e(\hat n)n^H_e(\hat n)\mathcal{G}(\nu, T_e);\, \textbf{when inelastic inverse Compton scattering is efficient},\\\nonumber
    \Delta T^\nu_{\rm cw}(\hat n)\sim & -T_{\rm CMB}\tau_{\rm cw}(\hat n) \mathcal{J}^\nu_{\{I, T_{\rm CMB}\}} + \mathcal{H}^\nu_{\{I, T_{\rm e}\}}\int \tau'_{\rm cw}(\hat n) T_{\rm eff}(\tau')\exp(-\tau(\hat n)- \tau')d\tau' - T_{\rm CMB}\tau_{\rm cw}(\hat n) (\vec {v}_{\rm cw}(\hat n).\hat n/c)\mathcal{J}^\nu_{\{I, T_{\rm CMB}\}}; \, \\ &\textbf{when elastic Thomson  scattering is efficient},\label{eq:ta2}
\end{align}
\end{widetext}
where $n^H_e (\hat n)$ denotes the hot electrons with temperature $T_e (\hat n)$ for sources in the direction $\hat n$ that are contributing efficiently in the inverse Compton scattering process, having a frequency dependence denoted by $\mathcal{G}(\nu, T_e)$, and the last equation is valid only in the RJ limit and optically thin system. 

The above expressions indicate that for the spatial distribution where hot electrons are the dominant contributors, CMB photons will undergo the SZ effect, and when cold electrons are dominant, the cosmic-web optical depth effect would be dominant, i.e. when $\Delta T_{\rm SZ}/T_{\rm CMB}\rightarrow 0$, $\Delta T_{\rm cw}/T_{\rm CMB} \rightarrow -\tau_{\rm cw}$, resulting in a spatial anisotropy (and no distortion in the CMB blackbody) which follows the same frequency dependence as CMB anisotropy and cannot be distinguished using multiple frequency channels. As a result, there will be an additional decrement in the CMB temperature (or cold spots) around spatial regions where cold electrons are present in quantity. In the outskirts of galaxies or cosmic filaments, where cold electrons are dominant, the strength of the signal for an inhomogeneous distribution would vary as
\begin{equation}
    \Delta T_{\rm cw}\sim  -2\times 10^{-5}\times T_{\rm CMB}\bigg(\frac{n^c_e}{10^{-5} \rm{cm}^{-3}}\bigg)\bigg(\frac{l}{1 \rm {Mpc}}\bigg), 
\end{equation}
which is at the tens-of-micro-Kelvin level for electron density around $10^{-5}$ cm$^{-3}$, which agrees with observations as well as from cosmological simulations \cite{2019MNRAS.485..648P, 2018ApJ...865...91S,2017MNRAS.466.3810F,Mo:2022qxz,2024A&A...685A...8D}. In contrast, for a system with this electron density and with the electron temperature $T_e \leq 10^6$ K, the $\Delta T_{\rm SZ}$ is in the few-nano-Kelvin range at $\nu=150$ GHz. As a result, the effect from cosmic-web optical depth $\Delta T_{\rm cw}$ is orders of magnitude dominant over $\Delta T_{\rm SZ}$, and can be more easily detected in CMB fluctuations as a frequency-independent effect, rather than a frequency-dependent SZ effect. It is important to note here that the above estimate indicates that the optical depth due to the cosmic web is of the order $\tau_{\rm cw} \sim 10^{-5}$, which is certainly much smaller than the average optical depth $\bar \tau\approx 0.058$ \cite{2020A&A...641A...6P}. So, the general assumption that this effect is negligible on primary CMB anisotropies is valid. However, this effect combines with the CMB monopole temperature of about $2.7255$ K \cite{Fixsen:1996nj,2009ApJ...707..916F} and gives rise to a new additional secondary anisotropy from the low-redshift Universe, whose magnitude is comparable with the CMB primary anisotropy, but which would exhibit a different spatial distribution than the primary CMB signal. Along with this, the second term in Eq. \eqref{eq:ta2} receives contribution from the net emission from the inhomogeneous electrons in cosmic web, which is not at a same temperature as CMB and emits in a different spectral shape (denoted by $\mathcal{H}^\nu_{\{I, T_{\rm e}\}}$) and the third term induces patchy-kSZ term which follows the same spectral dependence as CMB,  with a velocity contributions from small scales in the cosmic-web, which can be $|v/c| \sim 10^{-2}-10^{-3}$. 
A numerical calculation to understand this effect by solving a radiative transfer equation in the presence of an inhomogeneous and anisotropic distribution of electrons in the cosmic web from cosmological simulations will be carried out in the future, which can provide more accurate results \cite{2019MNRAS.483.3336T,  Nelson:2018uso, Dave:2019yyq}.  

There are a few key aspects of the cosmic-web optical depth signal, which can play a key role in distinguishing it from other possible physical effects, which we list below:
\begin{itemize}
    \item The effect is an induced additional anisotropy in the CMB temperature without distorting the CMB blackbody and would exhibit no dependence on the frequency of the CMB photon. The signal is primarily dominant in the local Universe (low redshift) at a larger angular scale and would average to zero at larger redshifts. 
    \item The effect will be important in the outskirts of all cosmic structures such as galaxies and cosmic filaments where cold electrons are present, and would not depend strongly on the type of galaxy (elliptical, spiral, lenticular, etc.). Also, as the quantity depends on integrated cold electron density, the effect will be more for line of sights passing more close to the axis of the filament length, than perpendicular to it. 
    \item As the effect is common for all dense structures in the cosmic web, it would show up in stacking of galaxies and cosmic filaments, and will not be canceled at low redshift due to inhomogeneous cosmic bulk velocity flow and inhomogeneous distribution of electrons which are not at the same temperature as the CMB. Similarly, the effect would be also visible in the cross-correlation of CMB with matter distribution at low redshift.  
\end{itemize}

\section{Signatures on CMB and other Cosmic Observations}
Recent measurements of CMB anisotropy stacked over galactic halos and cosmic filaments from the low-redshift Universe ($z\leq 0.02$) have indicated a signature of excess cold fluctuations of the CMB at a statistical significance above three by multiple independent groups using Planck temperature observations \cite{Hansen:2023gra,Cruz:2024xbh,Feldman:2025fkg}. The observed signature is measured with an amplitude of approximately between $-10\,\mu$K and $-20\,\mu$K from galaxies of different types and also from cosmic filaments. The signal does not exhibit any variation with frequency and dominates primarily in galactic halos and goes close to zero at distances from the center of the galaxies/cosmic filaments above $\sim 2$ Mpc \cite{Cruz:2024xbh}. In particular, the work by \cite{GarciaLambas2024} have shown that the signal of cold anisotropies is particularly strong in the direction of Eridanus super-group, which also has a very large recession velocity about a few 1000 km/s \cite{Tully:2019ngb} away from us. This observation matches very well with the expected outcome from the mechanism proposed in this work due to the local matter anisotropy in the cosmic web optical depth. 

This new physical effect of cosmic-web optical depth proposed in this paper matches well with the observed phenomena. All the physical properties of the measured signal agree with the signature of the cosmic-web optical depth. The measured cold fluctuations of the CMB can be translated to the first inference of the cosmic-web column density $\mathcal{D}_{\rm cw} \equiv  \sum_n \Delta T_{\rm cw}(\hat n)/(T_{\rm CMB}\sigma_T)$ using $T_{\rm CMB}= 2.7255$K as
\begin{equation}
    \mathcal{D}_{\rm cw}= (0.5-1.1) \times 10^{19}\, \rm{cm}^{-2},
\end{equation}
which indicates the line-of-sight-integrated spatial distribution of cold inhomogeneous electrons in the galactic halos and cosmic filaments. 

There are two smoking gun features of this signal over other effects, namely (i) this would be frequency independent (no distortion in CMB blackbody) and also show up in all-sky radio observations of the CMB temperature (over the frequency range $\sim 0.1-1$ GHz), and (ii) this would exhibit a non-zero cross-correlation signal with other tracers of electron density in the same galaxy halos such as Dispersion  Measure from well-localised extragalactic Fast Radio Bursts (FRBs) \cite{TheCHIMEFRB:2026nji} only in the very low redshift Universe. As several low-frequency measurements of the cosmic radiation field are possible from ongoing/upcoming surveys from frequency channels below $1$ GHz, the signatures of cosmic-web optical depth estimated in this work can be verified. The measurement of such a signal will decisively confirm the detection of cosmic-web optical depth and will open a new window to estimate the fraction of cold electrons in the Universe and may be able to resolve the decades-long missing baryon problem.

\section{Conclusion and Future Outlook}

We propose a new inevitable physical effect of interaction of cold electrons present in the cosmic web with even colder CMB photons through Thomson scattering. Such an effect is primarily important for the fraction of electrons which are not efficiently undergoing inelastic inverse Compton scattering due to their low energies. This effect leads to an additional non-zero optical depth in the cosmic web, leading to an excess amount of fluctuations in the temperature of the CMB when passing through the over-dense regions in the cosmic web. The effect exhibits the same frequency dependence as primary CMB anisotropy, and would be present in the CMB maps obtained from space-based and ground-based CMB experiments. We show that a few recent measurements of excess cold fluctuations in the CMB in the galactic halos and cosmic filaments in the low-redshift 2MASS dataset can be explained by this physical effect without invoking physics beyond the standard model. These measurements of excess cold anisotropies in the CMB lead to an inference of the cosmic-web column density of $\mathcal{D}_{\rm cw} \sim 1.1\times 10^{19}$ cm$^{-2}$.   

A major scientific outcome of this new signature is its ability to discover the cold electron density component in the cosmic web, which is not visible through the SZ effect. The measurement of this signal by cross-correlating with galaxy surveys or stacking galaxy halos and cosmic filaments will be able to make a measurement of this cold electron density component and can resolve the decades-long missing baryon problem. In future work, new analysis techniques will be developed to measure this signal from different observables and characterize the morphology of cold electrons in the cosmic web, and also to quantify the signal better from numerical simulations.

In future, measurement of this signal from high-resolution CMB experiments such as the Atacama Cosmology Telescope \cite{AtacamaCosmologyTelescope:2025vnj}, South Pole Telescope \cite{SPT-3G:2026krg}, Simons Observatory \cite{SimonsObservatory:2018koc}, and in future from CMB-S4 \cite{CMB-S4:2022ght}, CMB-HD \cite{Sehgal:2020yja}, in conjunction with radio observations from Canadian Hydrogen Intensity Mapping Experiment \cite{2022ApJS..261...29C}, MeerKAT \cite{Bernardi:2017rat} and the Square Kilometre Array \cite{Schwarz:2015pqa} brings a new avenue to see the unseen electrons in the cosmic web and robustly detect the signatures by cross-correlating or stacking with the large-area galaxy surveys such as Dark Energy Spectroscopic Instrument \cite{DESI:2025fxa}, SPHEREx \cite{SPHEREx:2018xfm}, Vera Rubin Observatory \cite{2026rubn.confE...4B}, Euclid \cite{Aussel:2026mhv}, and Nancy Grace Roman Space Telescope \cite{Roman:2026zhz}. Such a multi-band search of the cosmic-web optical depth signal is likely to bring a deeper understanding of the multi-phase cosmic galactic medium and shed light on the missing baryon problem in the near future.   

\section*{Acknowledgments}
This work is a part of the ⟨Data$|$Theory⟩ Universe Lab, which is supported by the Tata Institute of Fundamental Research  and the Department of Atomic Energy, Government of India under
Project Identification No. RTI 4012.  SM is also supported by the Prime Minister Early Career Research Award, Anusandhan National Research Foundation, Government of India.

\bibliography{apssamp}% Produces the bibliography via BibTeX.

\end{document}